\pdfoutput=1
\documentclass[aps,prl,twocolumn,superscriptaddress,amsfont,graphicx,nofootinbib,preprintnumbers]{revtex4-2}
\usepackage{graphicx}
\usepackage{amsmath}
\usepackage{slashed}
\usepackage{color,graphicx,epsfig}
\usepackage{ifpdf}
\usepackage{bm}
\usepackage{color}
\usepackage[english]{babel}
\usepackage{graphicx}
\usepackage{amsfonts}
\usepackage{amssymb}
\usepackage{braket}
\usepackage{hyperref}
\usepackage{xspace}
\usepackage{enumerate}
\usepackage{booktabs}

\newcommand{\gsim}{\;\rlap{\lower 3.5 pt \hbox{$\mathchar \sim$}} \raise 1pt \hbox {$>$}\;}
\newcommand{\lsim}{\;\rlap{\lower 3.5 pt \hbox{$\mathchar \sim$}} \raise 1pt \hbox {$<$}\;}

\begin{document}
\title{Complete Two-Loop Renormalization of Bosonic SMEFT with Nuisance Operators}

\affiliation{Institute of High Energy Physics, Chinese Academy of Sciences, Beijing 100049, P. R. China}

\affiliation{School of Data Science and Artificial Intelligence, Wenzhou University of Technology, Wenzhou, P. R. China}

\affiliation{School of Physical Sciences, University of Chinese Academy of Sciences, Beijing 100049, P. R. China}

\affiliation{Center for Theoretical Physics, Henan Normal University, Xinxiang 453007, P. R. China}

\affiliation{Institute of Theoretical Physics, Chinese Academy of Sciences, Beijing 100190,  P. R. China}

\author{Jianpeng Dai}
\email{daijianpeng@wzut.edu.cn}
\affiliation{School of Data Science and Artificial Intelligence, Wenzhou University of Technology, Wenzhou,  P. R. China}

\author{Tao Liu}
\email{liutao86@ihep.ac.cn}
\affiliation{Institute of High Energy Physics, Chinese Academy of Sciences, Beijing 100049, P. R. China}
\affiliation{School of Physical Sciences, University of Chinese Academy of Sciences, Beijing 100049, P. R. China}

\author{Bolin Wen}
\email{blwen@ihep.ac.cn}
\affiliation{Institute of High Energy Physics, Chinese Academy of Sciences, Beijing 100049, P. R. China}
\affiliation{School of Physical Sciences, University of Chinese Academy of Sciences, Beijing 100049, P. R. China}

\author{Jin Min Yang}
\email{jmyang@itp.ac.cn}
\affiliation{Center for Theoretical Physics, Henan Normal University, Xinxiang 453007, P. R. China}
\affiliation{Institute of Theoretical Physics, Chinese Academy of Sciences, Beijing 100190,  P. R. China}

\preprint{}

\begin{abstract}
High-precision interpretations of collider data within the Standard Model Effective Field Theory (SMEFT) increasingly rely on automated higher-order predictions. In addition to physical operators, a consistent renormalization demands a complete set of unphysical nuisance operators, which do not contribute on shell but are essential for eliminating ultraviolet divergences in off-shell Green's functions. In this Letter, we determine for the first time the complete set of two-loop counterterms for all nuisance operators in the bosonic SMEFT, completing its full two-loop renormalization and yielding finite field anomalous dimensions and \(\beta\) functions. Our results provide a key benchmark for automated two-loop calculations and lay the groundwork for future three-loop bosonic \(\beta\)-function analyses.
\end{abstract}

\maketitle
Effective field theory (EFT) offers a systematic framework to describe physical phenomena at a given energy scale, encoding short-distance dynamics into a series of operators suppressed by powers of a characteristic high-energy scale. In high-energy physics, SMEFT extends the SM by incorporating higher-dimensional operators compatible with its gauge symmetries, thus establishing a model-independent framework to parameterize potential new physics beyond the SM. Given the extensive global analyses of experimental data currently underway within the SMEFT framework, it has become evident that precise EFT predictions are indispensable for probing the scale of new physics. SMEFT computations up to one-loop accuracy in Quantum Chromodynamics have been automated~\cite{Degrande:2020evl,Braun:2025afl}. 
One-loop electroweak corrections have also been investigated for a variety of processes, e.g. in Refs.~\cite{Hartmann:2015aia,Boughezal:2019xpp,Biekotter:2023xle,Asteriadis:2024xuk,Bellafronte:2025jbk,Biekotter:2026dlb}. 
Furthermore, efforts have also been made to incorporate the two-loop corrections~\cite{Deutschmann:2017qum, Borowka:2018pxx, Heinrich:2022idm, Heinrich:2023rsd, Gauld:2023gtb, Haisch:2022nwz, Kidonakis:2023htm}. 

Since higher-order calculations may generate ultraviolet divergences, renormalization is crucial in EFT, which absorbs these divergences by replacing all fields and parameters with their renormalized counterparts multiplied by renormalization constants order by order in the EFT expansion. 
Consequently, renormalization group equations (RGEs) govern the scale dependence and mutual mixing of high-dimensional operators. Evolving the Wilson coefficients via RGEs across different energy scales resums logarithmic corrections, thus enhancing both perturbative convergence and theoretical precision.

The one-loop renormalization of the dimension-six SMEFT was completed in 2013~\cite{Jenkins:2013zja,Jenkins:2013wua,Alonso:2013hga}.
Over the past few years, efforts have been directed toward the two-loop renormalization, necessitating the computation of the corresponding two-loop anomalous dimensions~\cite{Bern:2019wie,Bern:2020ikv,Jenkins:2023rtg,Jenkins:2023bls,Fuentes-Martin:2023ljp,deVries:2019nsu,Fuentes-Martin:2022vvu,
Aebischer:2022anv,Aebischer:2024xnf,DiNoi:2024ajj,Born:2024mgz,Guedes:2025sax,DiNoi:2025tka,DiNoi:2025arz,Haisch:2025lvd,Haisch:2025vqj,Duhr:2025zqw,Duhr:2026btw}. 
Recently, the two-loop renormalization for the fermionic sector of SMEFT has become available~\cite{Banik:2025wpi,Born:2026xkr}.
Instead of constructing all the counterterms and adding the corresponding one-loop diagrams explicitly, R$^*$ operation method~\cite{Chetyrkin:1982nn, Chetyrkin:1984xa, Smirnov:1985yck}, which identify and subtract the divergent subdiagrams directly, has been used in recent SMEFT calculations, where bosonic and fermionic parts were carried out independently~\cite{Born:2024mgz,Guedes:2025sax,Banik:2025wpi,Born:2026xkr}.
Ref.~\cite{Manohar:2024xbh} pointed out that in the \(\mathcal{O}(N)\) model, although equation-of-motion (EOM) operators, which are closely related to field redefinitions, cannot alter the physical \(S\)-matrix, the Green's functions and field anomalous dimensions can become divergent if neglecting the renormalization effects of these operators\footnote{$\beta$ function does not involve any counterterm for the redundant couplings as argued in Ref.~\cite{Thomsen:2025kka}.}.  
Besides the EOM operators, gauge-variant operators which are BRST-exact also have to be introduced during the renormalization, and they could also bring divergences in Green's functions and filed anomalous dimensions~\cite{Dixon:1974ss,Kluberg-Stern:1975ebk,Joglekar:1975nu,Deans:1978wn,Collins:1984xc}.

This Letter aims to identify and determine the complete set of two-loop counterterms, including all unphysical operators. We believe this may not only advance our understanding of SMEFT renormalization but also provide essential ingredients for computing two-loop corrections, potentially paving the way for fully automated two-loop calculations within the SMEFT. 
Technically, however, computing these counterterms is highly nontrivial. It requires first isolating the contributions of different operators in off-shell Green's functions and then assembling the target operators across various Green's functions. 
Furthermore, the number of gauge-breaking operators can be considerable, and for multi-leg processes—especially six-gluon amplitudes—the tensor structures become exceedingly complex, rendering the calculations extremely cumbersome.
Therefore, we limit our analysis in this work to the bosonic sector of the SMEFT.

The purely bosonic sector of the SMEFT consists of the \(SU(3)_C \times SU(2)_L \times U(1)_Y\) gauge fields \(G_\mu^a, W_\mu^I, B_\mu\) and the Higgs doublet \(H\), with the gauge couplings \(g_1, g_2, g_3\) and the Higgs self-coupling \(\lambda\). At dimension six, these fields generate nine CP-even and six CP-odd operators, which are conventionally classified into \(X^3\), \(H^4D^2\), \(H^2X^2\), and \(H^6\) categories. 
Given the extensive number of these operators and the associated Wilson coefficients, we omit their explicit forms here; their definitions and notations follow Ref.~\cite{Jenkins:2013zja}, except that the we explicitly retain the \(1/\Lambda^2\) factor in the corresponding Lagrangian terms. 
Throughout our calculations, we fix the gauge with \(\xi_r=1\) for the gauge fields, with the corresponding non-Abelian ghost fields \(c_2\) and \(c_3\) properly included.

To calculate the counterterms, $\tt QGRAF$~\cite{Nogueira:1991ex} is used for the generation of one particle-irreducible Feynman
diagrams. We employ $\tt FeynRules$~\cite{Alloul:2013bka} to generate the tree-level Feynman rules for the SMEFT. The rules for the nuisance operators, which are required for counterterm insertions in one-loop amplitudes, are obtained in parallel with the derivation of their explicit forms. All algebraic calculations for the Feynman diagrams are performed with the help of $\tt FORM$~\cite{Vermaseren:2000nd}. 

We adopt dimensional regularization in the modified minimal subtraction (\(\overline{\mathrm{MS}}\)) scheme, where the spacetime dimension is defined as \(D = 4 - 2\epsilon\). To distinguish between ultraviolet and infrared divergences, an additional auxiliary mass \(M\) is assigned to the denominator of gauge boson and ghost propagators; the Higgs field requires no such treatment due to its intrinsic mass term $\mu^2 H^\dagger H$ in the Lagrangian. Now we are left with tensor integrals with all the external momenta off-shell. Since we are concerned only with the ultraviolet behavior, we assume that all external momentum scales are much smaller than the mass scales \(M\) and \(\mu\), while the loop momenta are of the same order as \(M\) and \(\mu\). Therefore, by performing a Taylor expansion of the propagator denominators in the external momenta as far as needed, the integrals reduce to tadpole tensor integrals independent of external momenta which can be easily transformed to scalar integrals. We employ \texttt{Kira}~\cite{Klappert:2020nbg} to reduce these scalar integrals to master integrals, from which the ultraviolet poles are readily extracted. Furthermore, these poles are verified numerically using \texttt{AMFlow}~\cite{Liu:2017jxz,Liu:2022chg}.

Note that introducing the auxiliary mass \(M\) can generate UV divergences \(\propto M^2\) in the original amplitudes. While this poses no problem for one-loop renormalization since we can safely set \(M=0\), it becomes problematic when such a one-loop diagram appears as a subgraph within a two-loop topology. The \(M^2/\epsilon\) divergence from the subgraph multiplies the \(1/M^2\) term from the remaining part, leading to incorrect contributions. 
Therefore, one-loop counterterms proportional to \(M^2\) must be included to eliminate this effect. 
The auxiliary mass method has been successfully employed for five-loop renormalization in QCD~\cite{Luthe:2016xec,Luthe:2017ttc}, where it was found that only the gluon acquires such gauge-breaking mass counterterms \(\propto M^2\). 
In contrast, within the SMEFT, the structure of the counterterms becomes more intricate due to the high-dimensional operators suppressed by $1/\Lambda^2$. Below, we explicitly list all such counterterms derived in our calculation.
We find that the auxiliary mass \(M\) generates gauge-breaking mass counterterms for the non-Abelian gauge bosons and the Higgs doublet, while the Abelian field and the ghost fields remain unaffected at this order. These one-loop counterterms are given by
\begin{align}
 \Delta\mathcal L^{(1)}_{M,\mathrm{mass}}
 ={}&\tfrac12\delta M_G^2\,G_\mu^aG^{a\mu}
     +\tfrac12\delta M_W^2\,W_\mu^IW^{I\mu}\notag\\
 &+\delta\mu_{H,M}^2\,H^\dagger H ,
\end{align}
with the corresponding coefficients
\begin{align}
 \delta M_G^2 &= -\frac{3aM^2}{\epsilon}\,g_3^2, 
 \qquad 
 \delta M_W^2 = -\frac{2aM^2}{\epsilon}\,g_2^2,\notag \\[2mm] 
 \delta\mu_{H,M}^2
 &= -\frac{aM^2}{\epsilon}\Bigg[\frac34(g_1^2+3g_2^2) \notag \\
 &\qquad\qquad +\frac{6M^2}{\Lambda^2}(C_{HB}+3C_{HW}+8C_{HG})\Bigg].
\end{align}
Here \(a = 1/(16\pi^2)\) is the loop factor. Throughout this Letter, \(C_X\) represents the Wilson coefficient of the corresponding operator \(Q_X\) (e.g., \(C_{HB}\) for \(Q_{HB}\)).
Furthermore, the dimensional compensation from the \(1/\Lambda\) expansion induces analogous counterterms for dimension-four operators.
For the scalar and mixed sectors, we obtain
\begin{align}
 \Delta\mathcal L^{(1)}_{M,H^4}
 ={}&-\frac{aM^2}{\epsilon\Lambda^2}(H^\dagger H)^2
 \bigg[6g_1^2C_{HB}+18g_2^2C_{HW} \notag \\
 &\hspace{2mm}
   +\tfrac34(g_1^2+g_2^2)C_{HD}+6g_1g_2C_{HWB}\bigg], \notag \\
 \Delta\mathcal L^{(1)}_{M,H^2W^2}
 ={}&-\frac{3aM^2}{\epsilon\Lambda^2}\,g_2^2C_{HW}
      (H^\dagger H)W_\mu^I W^{I\mu}, \notag \\
 \Delta\mathcal L^{(1)}_{M,H^2G^2}
 ={}&-\frac{9aM^2}{2\epsilon\Lambda^2}\,g_3^2C_{HG}
      (H^\dagger H)G_\mu^a G^{a\mu}.
\end{align}
For the pure-gauge operators \(Q_W\) and \(Q_G\), the counterterms exhibit a nontrivial structure as expected. To express them compactly, we decompose the field strength tensors as \(X_{\mu\nu}^A = X^A_{1,\mu\nu} + X^A_{2,\mu\nu}\), where \(X^A_{1,\mu\nu} = \partial_\mu X_\nu^A - \partial_\nu X_\mu^A\) and \(X^A_{2,\mu\nu} = g_X f_X^{ABC} X_\mu^B X_\nu^C\) (with \(X=W,G\)). Using the shorthand notation \(X_{1}\cdot X_{2} \equiv X_{1,\mu\nu}^A X_{2}^{A,\mu\nu}\), we find
\small
\begin{align}
 \Delta\mathcal L^{(1)}_{M,Q_W}
 ={}&\frac{aM^2g_2C_W}{\epsilon\Lambda^2}
   \bigg(18 W_{1}^2
       +\tfrac{69}{2}W_{1}\!\cdot W_{2}
       +\tfrac{33}{2}W_{2}^2\bigg), \notag  \\
 \Delta\mathcal L^{(1)}_{M,Q_G}
 ={}&\frac{aM^2g_3C_G}{\epsilon\Lambda^2}
   \bigg(27 G_{1}^2
       +\tfrac{207}{4}G_{1}\!\cdot G_{2}
       +\tfrac{99}{4}G_{2}^2\bigg).
\end{align}
\normalsize 


\begin{table*}[t]
\caption{\label{tab:nuisance}Nuisance operators 
generated at one and two loops via an insertion of the physical operator
\(\mathcal O_{HW}=(H^\dagger H)W^I_{\mu\nu}W^{I\mu\nu}\). Counterterms are given in units of
\(C_{HW}/\Lambda^2\) and the dot product denotes the contraction of \(SU(2)\) indices.}
\centering
\small
\setlength{\tabcolsep}{0pt}
\setlength{\jot}{2pt}
\renewcommand{\arraystretch}{1.15}
\begin{tabular*}{\textwidth}{@{\extracolsep{\fill}} l l l @{}}
\toprule
Nuisance operators & Off-shell Green's functions & Counterterms  \\
\midrule
\multicolumn{3}{@{}l}{Class IIa}\\[2pt]
\(\mathcal N_{H^3}=(H^\dagger H)(H^\dagger E_H+\mathrm{h.c.})\) &
 \(H^4\,,\ H^6\) &
 \(\begin{aligned}
 &\frac{9a g_2^2}{2\epsilon}
 {}+\frac{a^2g_2^2}{\epsilon^2}\bigl(-\tfrac{21}{8}g_1^2+\tfrac{81}{2}\lambda-\tfrac{303}{8}g_2^2\bigr)\\
 &{}+\frac{a^2g_2^2}{\epsilon}\bigl(-\tfrac{43}{16}g_1^2-\tfrac92\lambda+\tfrac{1499}{48}g_2^2\bigr)
 \end{aligned}\)\\[4pt]
\(\mathcal N_{HD^2}=(D^2H)^\dagger E_H+\mathrm{h.c.}\) &
 \(HH,\ HHWW\) & \(-\dfrac{3a^2g_2^2}{8\epsilon}\)\\[4pt]
\(\mathcal N_{BJ}=g_1J_Y^\mu E_{B\mu}\) & \(HHB,\ H^4\) &
 \(-\dfrac{a^2g_2^2}{\epsilon}\)\\[4pt]
\(\mathcal N_{WJ}=g_2J_W^\mu\cdot E_{W\mu}\) &
 \(\begin{gathered}HHW,\ HHWW, H^4\end{gathered}\) &
 \(-\dfrac{9a^2g_2^2}{2\epsilon^2}
 +\dfrac{a^2}{\epsilon}\bigl(12\lambda-\tfrac12g_1^2-\tfrac{127}{12}g_2^2\bigr)\)\\[4pt]
\(\mathcal N_{WX}=(D_\nu W^{\nu\mu})\cdot E_{W\mu}\) &
 \(WW,\ HHW\) & \(\dfrac{a^2g_2^2}{3\epsilon}\)\\[4pt]
\midrule
\multicolumn{3}{@{}l}{Class IIb}\\[2pt]
\(\mathcal N_W=(H^\dagger H)\big[W_\mu\cdot E_W^\mu-(\partial_\mu\bar c_2)\cdot\partial^\mu c_2\big]\) &
 \(\begin{gathered}HHWW,\\HHWWW,\\HH\bar c_2c_2\end{gathered}\) &
 \(\begin{aligned}
 &-\frac{6a g_2^2}{\epsilon}
 {}+\frac{a^2g_2^2}{\epsilon^2}\bigl(\tfrac92g_1^2-36\lambda+\tfrac{113}{2}g_2^2\bigr)\\
 &{}-\frac{191a^2g_2^4}{6\epsilon}
 \end{aligned}\)\\[4pt]
\(\mathcal N_{c_2}=(\partial_\mu\bar c_2)\cdot D^\mu[(H^\dagger H)c_2]\) &
 \(\begin{gathered}HH\bar c_2c_2, HHW\bar c_2c_2\end{gathered}\) &
 \(\dfrac{6a^2g_2^4}{\epsilon^2}-\dfrac{5a^2g_2^4}{\epsilon}\)\\[4pt]
\(\mathcal N_U=E_H^\dagger i\nabla_Y^\mu(W_\mu H)+\mathrm{h.c.}\) &
 \(HHW\) & \(-\dfrac{3a^2g_2^3}{2\epsilon^2}-\dfrac{a^2g_2^3}{4\epsilon}\)\\[4pt]
\(\mathcal N_{W^2H}=E_H^\dagger W_\mu W^\mu H+\mathrm{h.c.}\) &
 \(\begin{gathered}HHWW\end{gathered}\) &
 \(-\dfrac{3a^2g_2^4}{2\epsilon^2}+\dfrac{5a^2g_2^4}{4\epsilon}\)\\[2pt]
\bottomrule
\end{tabular*}
\end{table*}


Having completed the discussion on the extra counterterms induced by auxiliary mass $M$, we turn to the remaining renormalization in SMEFT. As noted earlier, beyond the standard operator mixing among the tree-level physical operators, the contributions from two classes of nuisance operators also play an important role. While nuisance operators cancel exactly on-shell and do not contribute to the final physical S-matrix, they are indispensable for achieving a consistent renormalization of off-shell Green functions. Neglecting them may render the calculation of the correct S-matrix impossible in conventional computational frameworks. The first class (Class IIa) corresponds to gauge-invariant operators that vanish by the EOM, reflecting the freedom of field redefinitions in EFT. The second class (Class IIb), on the other hand, consists of BRST-exact operators that explicitly break gauge symmetry. 

A practical challenge in our calculation is that UV divergences within a single Green's function generally receive contributions from multiple distinct operators. To extract the specific counterterm for a given operator, one must systematically isolate its individual contributions across various Green's functions.
Unlike physical and Class IIa operators, the explicit forms of IIb operators and their number emerging in a given Green's function remain unknown until derived from loop calculations\footnote{Another way is to write down all possible IIb operators and compute their counterterms. However, we believe that this merely displaces the problem rather than solving it.}.  
Specifically, some Class IIb operators do not mix with physical operators at one loop but manifest themselves at two loops. These intricate features dictate a manual order-by-order calculation, as a fully automated procedure currently remains unfeasible.

As discussed in Refs.~\cite{Dixon:1974ss,Kluberg-Stern:1975ebk,Joglekar:1975nu,Deans:1978wn,Collins:1984xc}, EOM and BRST invariance are the two key elements for constructing nuisance operators. For Class IIa operators, we first infer the underlying EOM from the external-momentum-dependent divergences in lower-point Green's functions to obtain the operators. We subsequently validate this assumption by analyzing their divergent structures across other Green's functions, a process which is generally quite straightforward.
The strategy for Class IIb operators parallels that of Class IIa, but their explicit forms cannot be directly inferred. Instead, leveraging the divergent structures in lower-point Green's functions, we first construct a seed operator with ghost number $-1$. The corresponding Class IIb operators are then derived via the BRST variation of this seed.

Taking \(\mathcal{O}_{HW}\) as an illustrative example, we detail the extraction of the nuisance operators and their counterterms, with the results summarized in Table~\ref{tab:nuisance}. The complete results for all bosonic operators are provided in the submitted ancillary files. 
Following the conventions of Ref.~\cite{Jenkins:2013zja}, EOM for the Higgs and gauge fields are given by
\begin{align}
 E_H &= -D^2H + \mu^2H - 2\lambda(H^\dagger H)H, \nonumber\\
 E_W^{\mu,I} &= (D_\nu W^{\nu\mu})^I + g_2 J_W^{\mu,I}, \nonumber \\
 E_B^\mu &= \partial_\nu B^{\nu\mu} + g_1 J_Y^\mu, 
\end{align}
with the currents
\begin{align}
 J_W^{\mu, I} =  \frac{i}{2} H^\dagger \overleftrightarrow{D}^{\mu,I} H, \quad J_Y^\mu =  i H^\dagger Y_H \overleftrightarrow{D}^\mu H.   
\end{align}
Here \(D^\mu\) denotes the gauge covariant derivative and we define \(\nabla_Y^\mu = \partial^\mu - i g_1 Y_H B^\mu\) for the \(U(1)_Y\) part to avoid any ambiguity.

We first calculate the Class IIa operators, which are relatively simple. It is worth noting that only one operator, \(\mathcal{N}_{H^3}\), is generated at one loop, while four additional operators appear at the two-loop order. The underlying EOM are deduced from the specific momentum structures within the divergences of the Green's functions listed in the second column of Table~\ref{tab:nuisance}. Once the EOM are isolated, the exact forms of these Class IIa operators can be readily constructed using gauge invariance and dimensional analysis. As the same column shows, a single process (e.g., \(HHW\) or \(HHWW\)) can receive contributions from multiple distinct operators. Consequently, after subtracting the divergent contributions of the physical operators and the identified Class IIa operators, the remaining divergences are attributed to Class IIb operators.

Before discussing IIb operators, we briefly recall the procedure of Ref.~\cite{Deans:1978wn} for generating them from seed operators. Let \(\phi_i\) denote the fields in the Lagrangian, whose BRST variations are local products of fields (composite operators). Introducing external sources \(K_i\) for these composite operators and incorporating them into the action \(S_0\), the corresponding Class IIb operator is obtained by acting with the BRST transformation on the seed operator, where the key variation is \(\sum_i \frac{\delta S_0}{\delta \phi_i} \frac{\delta}{\delta K_i}\), followed by setting all sources to zero.

After the aforementioned subtractions, we obtain the following residual momentum structure in the local pole of the one-loop \(HHWW\) Green's function:
\begin{equation}
 p^\mu p^\nu + q^\mu q^\nu - g^{\mu\nu}(p^2+q^2), 
\end{equation}
where \(p\) and \(q\) are the incoming momenta of the two external weak gauge bosons. This structure corresponds to the tree-level vertex of \((H^\dagger H)W_\mu^I E_W^{I\mu}\). Leveraging the quantum EOM that relates the ghost field to the external source, we construct the potential seed operator 
\begin{equation}
(H^\dagger H)(K_{W,\mu}^I + \partial_\mu \bar{c}_2^I)W^{I\mu}. 
\end{equation}
Applying the BRST variation to this seed yields
\begin{equation}
\mathcal{N}_W = (H^\dagger H)\big[W_\mu^I E_W^{I\mu} - (\partial_\mu \bar{c}_2^I)(\partial^\mu c_2^I)\big]. 
\end{equation}
Subsequently, the Green's functions for the \(HHWWW\) and \(HH\bar{c}_2 c_2\) processes serve as independent cross-checks for the derived counterterm coefficients of \(\mathcal{N}_W\).

We next focus on the new Class IIb operators generated at the two-loop level, namely \(\mathcal{N}_U\), \(\mathcal{N}_{W^2H}\), and \(\mathcal{N}_{c_2}\). As with \(\mathcal{N}_W\), we subtract all previously determined operator contributions, leaving residual structures that arise entirely from these new two-loop Class IIb operators. Then, the seeds for \(\mathcal{N}_U\) and \(\mathcal{N}_{W^2H}\) are constructed from the corresponding \(E_H\)-dependent Green's functions, following the same procedure as for \(\mathcal{N}_W\). As for \(\mathcal{N}_{c_2}\), its derivation relies on analyzing the residual pole of the \(HH\bar{c}_2 c_2\) Green's function, which is proportional to the square of the antighost momentum. It is natural to identify this structure with the ghost EOM, 
\begin{equation}
  E_{c_2} = (D_\mu \partial^\mu \bar{c}_2). 
\end{equation}
Using the corresponding ghost external source \(K_{c_2}\), we construct the seed operator \(\mathcal{F}_{c_2} = -K_{c_2}^a (H^\dagger H) c_2^a\), which yields
\begin{equation}
\mathcal{N}_{c_2} = (\partial_\mu \bar{c}_2) D^\mu[(H^\dagger H)c_2]. 
\end{equation}
The coefficients of this operator are also independently confirmed by the four- and five-point ghost Green's functions.

Once all counterterms are determined, the finite field anomalous dimensions and \(\beta\) functions follow directly. Since our \(\beta\) functions agree with the literature~\cite{Born:2024mgz,Guedes:2025sax}, which serves as a strong cross-check of our calculations, we omit them here for brevity. The field anomalous dimensions induced by SMEFT operators are presented below:
\small
\begin{align}
\gamma_H
&= a\,\chi_H\Bigl(-2C_{H\Box}+C_{HD}\Bigr) \notag \\
&\quad + a^2\,\chi_H \Biggl[
\Bigl(8\lambda-g_1^2-3g_2^2\Bigr) C_{H\Box} \notag \\
&\quad 
+\Bigl(-2\lambda+5g_1^2+6g_2^2\Bigr)C_{HD} \notag \\
&\quad 
+4g_1^2 C_{HB}
+12g_2^2 C_{HW}
+12g_1g_2 C_{HWB}+ \frac{15}{2} g_2^3 C_W
\Biggr], \notag \\
\gamma_B
&= -8a\,\chi_H C_{HB} \notag \\
&\quad +a^2\, \chi_H \Bigl[-\left(12g_1^2+48g_2^2\right)C_{HB}
+6g_1g_2 C_{HWB}\Bigr], \notag \\
\gamma_W
&= -8a\,\chi_H C_{HW}  + a^2\,\chi_H \Bigl[-\left(16g_1^2+44g_2^2\right)C_{HW}\notag \\
&\quad
+2g_1g_2 C_{HWB}-114g_2^3 C_W\Bigr], \notag \\
\gamma_G
&= -8a\,\chi_H C_{HG}
-a^2\,\chi_H \left(16g_1^2+48g_2^2\right)C_{HG}.
\end{align}
\normalsize
Here, $\chi_H \equiv \mu^2/\Lambda^2$.
Note that although we set \(\xi_r = 1\) in actual  calculations, we must treat \(\xi_r\) in the Lagrangian as  free parameters when extracting the anomalous dimensions and \(\beta\) functions.
Among the above results, it is interesting to see that, for the SMEFT operator contributions \(\gamma_{W,G}\) agree with the anomalous dimensions of the background \(W\) and \(G\) fields~\cite{Guedes:2025sax}, while pure SM corrections differ as expected. 


We have completed the two-loop renormalization of the bosonic SMEFT, focusing on the extraction of all counterterms including unphysical nuisance operators. In particular, we have explicitly determined, for the first time, the complete set of nuisance operator counterterms. By introducing an auxiliary mass to separate UV and IR divergences and applying a systematic order-by-order subtraction, we isolated the nuisance operators via their EOM structure and BRST variations. 
Our results yield two-loop \(\beta\) functions in agreement with existing literature, as well as finite two-loop field anomalous dimensions. Interestingly, the SMEFT-operator-induced contributions to \(\gamma_{W,G}\) are found to agree with the background-field anomalous dimensions.
The explicit counterterms derived in this work are essential for achieving a complete two-loop renormalization of the SMEFT. Our method can be directly extended to the fermionic sector, paving the way toward fully automated two-loop SMEFT calculations.
Moreover, combining these results with the auxiliary-mass-dependent two-loop counterterms, which are much simpler to compute than the physical and nuisance operator counterterms, would provide all ingredients necessary for calculating the three-loop bosonic \(\beta\) functions within our framework.


\bigskip {\bf Acknowledgements.} 
T.L. is grateful to Cen Zhang for useful discussions in the early stages of this project, and to Jiang-hao Yu and Shun Zhou for helpful discussions regarding nuisance operators in EFT. We acknowledge the use of DeepSeek for language polishing during the preparation of this manuscript. This work is supported in part by the National Natural Science Foundation of China (NNSFC) under grant Nos. 12375082, 12135013, 12335005 and by a PI Research Fund from Henan Normal University (5101029470335).


\begin{thebibliography}{99}

\bibitem{Degrande:2020evl}
C.~Degrande, G.~Durieux, F.~Maltoni, K.~Mimasu, E.~Vryonidou and C.~Zhang,
Phys. Rev. D \textbf{103} (2021) no.9, 096024

\bibitem{Braun:2025afl}
J.~Braun, B.~Campillo Aveleira, G.~Heinrich, M.~H{\"o}fer, S.~P.~Jones, M.~Kerner, J.~Lang and V.~Magerya,
SciPost Phys. Codeb. \textbf{62} (2026), 1



\bibitem{Hartmann:2015aia}
C.~Hartmann and M.~Trott,
Phys. Rev. Lett. \textbf{115} (2015) no.19, 191801

\bibitem{Boughezal:2019xpp}
R.~Boughezal, C.~Y.~Chen, F.~Petriello and D.~Wiegand,
Phys. Rev. D \textbf{100} (2019) no.5, 056023

\bibitem{Biekotter:2023xle}
A.~Biek{\"o}tter, B.~D.~Pecjak, D.~J.~Scott and T.~Smith,
JHEP \textbf{07} (2023), 115

\bibitem{Asteriadis:2024xuk}
K.~Asteriadis, S.~Dawson, P.~P.~Giardino and R.~Szafron,
Phys. Rev. Lett. \textbf{133} (2024) no.23, 231801

\bibitem{Bellafronte:2025jbk}
L.~Bellafronte, S.~Dawson, C.~Del Pio, M.~Forslund and P.~P.~Giardino,
Phys. Rev. Lett. \textbf{136} (2026) no.5, 051801

\bibitem{Biekotter:2026dlb}
A.~Biek{\"o}tter, L.~E.~G.~Maskos and B.~D.~Pecjak,
JHEP \textbf{07} (2026), 100

\bibitem{Deutschmann:2017qum}
N.~Deutschmann, C.~Duhr, F.~Maltoni and E.~Vryonidou,
JHEP \textbf{12} (2017), 063
[erratum: JHEP \textbf{02} (2018), 159]

\bibitem{Borowka:2018pxx}
S.~Borowka, C.~Duhr, F.~Maltoni, D.~Pagani, A.~Shivaji and X.~Zhao,
JHEP \textbf{04} (2019), 016

\bibitem{Heinrich:2022idm}
G.~Heinrich, J.~Lang and L.~Scyboz,
JHEP \textbf{08} (2022), 079

\bibitem{Heinrich:2023rsd}
G.~Heinrich and J.~Lang,
JHEP \textbf{05} (2024), 121

\bibitem{Gauld:2023gtb}
R.~Gauld, U.~Haisch and L.~Schnell,
JHEP \textbf{01} (2024), 192

\bibitem{Haisch:2022nwz}
U.~Haisch, D.~J.~Scott, M.~Wiesemann, G.~Zanderighi and S.~Zanoli,
JHEP \textbf{07} (2022), 054

\bibitem{Kidonakis:2023htm}
N.~Kidonakis and A.~Tonero,
Eur. Phys. J. C \textbf{84} (2024) no.6, 591


\bibitem{Jenkins:2013zja}
E.~E.~Jenkins, A.~V.~Manohar and M.~Trott,
JHEP \textbf{10} (2013), 087

\bibitem{Jenkins:2013wua}
E.~E.~Jenkins, A.~V.~Manohar and M.~Trott,
JHEP \textbf{01} (2014), 035

\bibitem{Alonso:2013hga}
R.~Alonso, E.~E.~Jenkins, A.~V.~Manohar and M.~Trott,
JHEP \textbf{04} (2014), 159



\bibitem{Bern:2019wie}
Z.~Bern, J.~Parra-Martinez and E.~Sawyer,
Phys. Rev. Lett. \textbf{124} (2020) no.5, 051601

\bibitem{Bern:2020ikv}
Z.~Bern, J.~Parra-Martinez and E.~Sawyer,
JHEP \textbf{10} (2020), 211

\bibitem{Jenkins:2023rtg}
E.~E.~Jenkins, A.~V.~Manohar, L.~Naterop and J.~Pag{\`e}s,
JHEP \textbf{12} (2023), 165

\bibitem{Jenkins:2023bls}
E.~E.~Jenkins, A.~V.~Manohar, L.~Naterop and J.~Pag{\`e}s,
JHEP \textbf{02} (2024), 131

\bibitem{Fuentes-Martin:2023ljp}
J.~Fuentes-Mart{\'\i}n, A.~Palavri{\'c} and A.~E.~Thomsen,
Phys. Lett. B \textbf{851} (2024), 138557

\bibitem{deVries:2019nsu}
J.~de Vries, G.~Falcioni, F.~Herzog and B.~Ruijl,
Phys. Rev. D \textbf{102} (2020) no.1, 016010

\bibitem{Fuentes-Martin:2022vvu}
J.~Fuentes-Mart{\'\i}n, M.~K{\"o}nig, J.~Pag{\`e}s, A.~E.~Thomsen and F.~Wilsch,
JHEP \textbf{02} (2023), 031

\bibitem{Aebischer:2022anv}
J.~Aebischer, A.~J.~Buras and J.~Kumar,
Phys. Rev. D \textbf{106} (2022) no.3, 035003

\bibitem{Aebischer:2024xnf}
J.~Aebischer, M.~Pesut and Z.~Polonsky,
Eur. Phys. J. C \textbf{84} (2024) no.7, 750

\bibitem{DiNoi:2024ajj}
S.~Di Noi, R.~Gr{\"o}ber and M.~K.~Mandal,
JHEP \textbf{12} (2024), 220

\bibitem{DiNoi:2025tka}
S.~Di Noi, B.~A.~Erdelyi and R.~Gr{\"o}ber,
JHEP \textbf{06} (2026), 177


\bibitem{DiNoi:2025arz}
S.~Di Noi and R.~Gr{\"o}ber,
Phys. Lett. B \textbf{869} (2025), 139878

\bibitem{Haisch:2025lvd}
U.~Haisch,
JHEP \textbf{06} (2025), 004

\bibitem{Haisch:2025vqj}
U.~Haisch and M.~Niggetiedt,
[arXiv:2507.20803 [hep-ph]].

\bibitem{Duhr:2025zqw}
C.~Duhr, A.~Vasquez, G.~Ventura and E.~Vryonidou,
JHEP \textbf{07} (2025), 160

\bibitem{Duhr:2026btw}
C.~Duhr, G.~Ventura and E.~Vryonidou,
JHEP \textbf{08} (2026), 151


\bibitem{Born:2024mgz}
L.~Born, J.~Fuentes-Mart{\'\i}n, S.~Kvedarait{\.{e}} and A.~E.~Thomsen,
JHEP \textbf{05} (2025), 121

\bibitem{Guedes:2025sax}
G.~Guedes and J.~Roosmale Nepveu,
JHEP \textbf{08} (2026), 055


\bibitem{Banik:2025wpi}
S.~Banik, A.~Crivellin, L.~Naterop and P.~Stoffer,
JHEP \textbf{02} (2026), 017

\bibitem{Born:2026xkr}
L.~Born, J.~Fuentes-Mart{\'\i}n and A.~E.~Thomsen,
JHEP \textbf{09} (2026), 106



\bibitem{Chetyrkin:1982nn}
K.~G.~Chetyrkin and F.~V.~Tkachov,
Phys. Lett. B \textbf{114} (1982), 340-344

\bibitem{Chetyrkin:1984xa}
K.~G.~Chetyrkin and V.~A.~Smirnov,
Phys. Lett. B \textbf{144} (1984), 419-424

\bibitem{Smirnov:1985yck}
V.~A.~Smirnov and K.~G.~Chetyrkin,
Theor. Math. Phys. \textbf{63} (1985), 462-469



\bibitem{Manohar:2024xbh}
A.~V.~Manohar, J.~Pag{\`e}s and J.~Roosmale Nepveu,
JHEP \textbf{05} (2024), 018

\bibitem{Thomsen:2025kka}
A.~E.~Thomsen,
JHEP \textbf{06} (2026), 011

\bibitem{Dixon:1974ss}
J.~A.~Dixon and J.~C.~Taylor,
Nucl. Phys. B \textbf{78} (1974), 552-560

\bibitem{Kluberg-Stern:1975ebk}
H.~Kluberg-Stern and J.~B.~Zuber,
Phys. Rev. D \textbf{12} (1975), 3159-3180

\bibitem{Joglekar:1975nu}
S.~D.~Joglekar and B.~W.~Lee,
Annals Phys. \textbf{97} (1976), 160

\bibitem{Deans:1978wn}
W.~S.~Deans and J.~A.~Dixon,
Phys. Rev. D \textbf{18} (1978), 1113-1126


\bibitem{Collins:1984xc}
J.~C.~Collins,
``Renormalization : An Introduction to Renormalization, the Renormalization Group and the Operator-Product Expansion,''
Cambridge University Press, 1984,

\bibitem{Nogueira:1991ex}
P.~Nogueira,
J. Comput. Phys. \textbf{105} (1993), 279-289


\bibitem{Alloul:2013bka}
A.~Alloul, N.~D.~Christensen, C.~Degrande, C.~Duhr and B.~Fuks,
Comput. Phys. Commun. \textbf{185} (2014), 2250-2300

\bibitem{Vermaseren:2000nd}
J.~A.~M.~Vermaseren,
[arXiv:math-ph/0010025 [math-ph]].




\bibitem{Klappert:2020nbg}
J.~Klappert, F.~Lange, P.~Maierh{\"o}fer and J.~Usovitsch,
Comput. Phys. Commun. \textbf{266} (2021), 108024


\bibitem{Liu:2017jxz}
X.~Liu, Y.~Q.~Ma and C.~Y.~Wang,
Phys. Lett. B \textbf{779} (2018), 353-357

\bibitem{Liu:2022chg}
X.~Liu and Y.~Q.~Ma,
Comput. Phys. Commun. \textbf{283} (2023), 108565



\bibitem{Luthe:2016xec}
T.~Luthe, A.~Maier, P.~Marquard and Y.~Schr{\"o}der,
JHEP \textbf{01} (2017), 081

\bibitem{Luthe:2017ttc}
T.~Luthe, A.~Maier, P.~Marquard and Y.~Schr{\"o}der,
JHEP \textbf{03} (2017), 020

\end{thebibliography}
\end{document}